\documentclass[aps,longbibliography,showpacs,twocolumn,superscriptaddress,amsmath,amssymb,verbatim]{revtex4-1}
\usepackage{mhchem}
\usepackage[thinlines]{easytable}
\usepackage{graphicx}
\usepackage{lmodern}
\usepackage{epstopdf}
\usepackage{dcolumn}
\usepackage{bm}
\usepackage{subfigure}
\usepackage{makecell}
\usepackage{amsmath} 
\usepackage[pdftex,colorlinks=true,citecolor=blue,linkcolor=blue,urlcolor=blue,bookmarks=true]{hyperref}
\usepackage{booktabs}
\usepackage{multirow} 
\usepackage{array} 

\usepackage{color}
\usepackage{textcomp}
\definecolor{red}{rgb}{1,0,0}

\definecolor{blue}{rgb}{0,0,1}

\definecolor{green}{rgb}{0,1,0}

\makeatother

\makeatother

\begin{document}

\title{Persistent spin dynamics in the disordered kagome lattice antiferromagnet K$_2$Co$_2$Mg$_3$Si$_{12}$O$_{30}$}

\author{M. Barik}

\affiliation{Department of Physics, Indian Institute of Technology Madras, Chennai 600036, India}
\author{J. Khatua}
\affiliation{Department of Physics, Sungkyunkwan University, Suwon 16419, Republic of Korea}
\author{U. Jena}

\affiliation{Department of Physics, Indian Institute of Technology Madras, Chennai 600036, India}
\author{Taeyun Kim}
\affiliation{Department of Physics, Sungkyunkwan University, Suwon 16419, Republic of Korea}
\author{Adam Berlie}
\affiliation{ISIS Pulsed Neutron and Muon Source, STFC Rutherford Appleton Laboratory,
	Harwell Campus, Didcot, Oxfordshire OX110QX, UK}
\author{Suheon Lee}
\affiliation{Center for Artificial Low Dimensional Electronic Systems, Institute for Basic Science, Pohang 37673, Republic of Korea}
\author{G. B. G. Stenning}
\affiliation{ISIS Facility, Rutherford Appleton Laboratory, Chilton, Didcot, Oxon OX11 0QX, United Kingdom}
\author{Kwang-Yong Choi}
\affiliation{Department of Physics, Sungkyunkwan University, Suwon 16419, Republic of Korea}
\author{P. Khuntia}
\email{pkhuntia@iitm.ac.in}
\affiliation{Department of Physics, Indian Institute of Technology Madras, Chennai 600036, India}
\affiliation{Quantum Centre of Excellence for Diamond and Emergent Materials,
Indian Institute of Technology Madras, Chennai 600036, India}


\begin{abstract}
The kagome spin lattice is a paradigmatic network where frustration induced strong quantum fluctuations and interplay  between competing degrees of freedom, offer a platform to realize emergent correlated states, including quantum spin-liquids. We investigate the magnetic properties of the disordered kagome lattice antiferromagnet K$_2$Co$_2$Mg$_3$Si$_{12}$O$_{30}$, where tetrahedrally coordinated Co$^{2+}$ ions occupy two thirds of the sites of a kagome network and nonmagnetic Mg$^{2+}$ the remainder, using magnetization, thermodynamics, and muon spin relaxation ($\mu$SR) measurements. Despite a moderate Curie-Weiss temperature of $-$13.5(4) K, no signature of long-range magnetic order is observed down to 50 mK in the ac susceptibility or 109 mK in the specific heat. Likewise, ZF-$\mu$SR shows no coherent oscillations down to at least 80 mK. The absence of a bifurcation between the zero-field-cooled (ZFC) and field-cooled (FC) susceptibility curves, absence of a frequency dependence of the ac-susceptibility maximum, and an one-third tail in the ZF-$\mu$SR spectra argue against conventional static spin freezing. Rather, the low-temperature broad maxima in the zero-field specific heat and ac susceptibility suggest the presence of short-range spin correlations. The absence of complete decoupling of the local fields under longitudinal fields (LF) up to 3000 Oe in LF-$\mu$SR is consistent with persistent spin dynamics at 80 mK. Furthermore, the power-law dependence of the zero-field $\mu$SR relaxation rate at low temperatures suggests a random-singlet state. Together, these results indicate K$_2$Co$_2$Mg$_3$Si$_{12}$O$_{30}$ as a promising Co$^{2+}$-based kagome magnet  hosting a dynamic ground state down to 50 mK.

\end{abstract}

\date{\today}

\maketitle

The incompatibility of spins in simultaneously minimizing their interaction energy in highly frustrated magnets, along with the subtle interplay between various competing exchange scales offers a route to realize exotic magnetic phases, including spin-liquid state \cite{khatua2023experimental,balents2010spin,lacroix_introduction_2011,diep_frustrated_2020,anderson1973resonating,PhysRevLett.116.107203,arh2022ising}. Spin liquids are highly entangled states  of quantum matter \cite{khuntia2019novel,jena2027topological} that evade long-range order or spin-freezing down to absolute zero and host fractionalized excitations and  emergent gauge fields \cite{lacroix_introduction_2011,takagi2019concept,khuntia2019novel,PhysRevB.93.140408,jena2025nature}. In this context, the kagome lattice is a prominent setting for realizing such unconventional states owing to low coordination and strong geometrical frustration \cite{PhysRevB.111.094408,PhysRevB.111.094408}. Moreover, the kagome Heisenberg antiferromagnet hosts an extensively degenerate manifold of classical ground states connected by local weathervane-type spin rotations, thereby enhancing low-energy fluctuations \cite{PhysRevB.73.214446,PhysRevB.47.15342}. 

Among candidate materials, Cu$^{2+}$-based kagome antiferromagnets with $S=1/2$ are prime contenders for realizing such dynamic ground state, with herbertsmithite serving as a prominent example \cite{khuntia2020gapless}. For larger spins, quantum fluctuations can still substantially reduce magnetic order and influence ground-state selection \cite{PhysRevB.84.224428}. The balance between magnetic order and fluctuations is also sensitive to magnetic anisotropy. In this aspect, the interplay between crystal electric field (CEF) and spin-orbit coupling (SOC) in Co$^{2+}-$ based systems account for their magnetic anisotropy and effective spin state. These effects manifest as Ising anisotropy in the kagome antiferromagnet
$\mathrm{MgCo_3(OH)_6Cl_2}$~\cite{PhysRevB.85.012402} and a strong
easy-axis single-ion anisotropy in $\mathrm{Co_4(OD)_6Cl_2}$ ~\cite{PhysRevB.85.174435}. In suitable octahedral environments, CEF and SOC can also give rise to a low-energy $J{_\mathrm{eff}}=1/2$ doublet in kagome magnets YCo$_3$(OH)$_{6.55}$Br$_{2.45}$ \cite{yu2024low}, BaCo$_3$(VO$_4$)$_2$(OH)$_2$ and Co$_3$V$_2$O$_7$(OH)$_2\cdot$2H$_2$O \cite{PhysRevX.10.031043,PhysRevLett.103.077207,boldrin2016orbital,PhysRevB.106.214421}. Nevertheless, despite the strong quantum fluctuations induced by $J_\text{eff}=1/2$ reduced moment, these materials undergo antiferromagnetic ordering \cite{PhysRevB.106.214421}. High spin kagome antiferromagnet MgCo$_3$(OH)$_6$Cl$_2$ undergoes partial spin freezing \cite{PhysRevB.85.012402}, while ZnCo$_3$(OD)$_6$Cl$_2$ undergoes magnetic ordering under an applied magnetic field \cite{PhysRevB.85.174435}, encouraging further exploration of quantum disordered ground states in alternative Co$^{2+}$ systems.

While most of the aforementioned kagome systems based on Co$^{2+}$ ions are surrounded by octahedral crystal fields, a handful number of such candidates are reported in tetrahedral CEF. In an ideal tetrahedral cubic CEF, Co$^{2+}$ ion generally stabilizes orbital singlet $^4A_2$ with $S=3/2$ \cite{decaroli2015c4h12n2,PhysRevB.28.3904}, that suppress first-order Jahn-Teller activity, which could otherwise relieve magnetic frustration due to structural distortion \cite{PhysRevB.87.064416}. A weak tetrahedral distortion, together with spin–orbit coupling, can introduce magnetic anisotropy and split spin quartet into Kramers doublets \cite{PhysRevB.65.144432}, where strong quantum fluctuations can suppress the magnetic order.

 Moreover, quenched disorder owing to antisite mixing constitutes an additional tuning parameter to suppress magnetic order by introducing exchange randomness and local crystal-field variations, stabilizing spin-liquid-like low-energy states \cite{khatua2022signature,PhysRevB.92.180411,kimchi2018scaling}. Furthermore, site dilution near the percolation threshold can give rise unconventional spin excitations and percolation-driven quantum criticality \cite{PhysRevLett.95.237206}. However, the reported site disordered kagome magnets in tetrahedrally coordinated Co$^{2+}$ undergo magnetic ordering or spin freezing \cite{PhysRevB.83.024405,PhysRevB.78.024408,markina2008thermodynamic}. In this context, kagome magnets comprising Co$^{2+}$ ion with a dynamic ground state remains underexplored. The experimental realization and theoretical investigation of such systems may open a new avenue in the ongoing search for spin-liquid-like dynamic states in Co$^{2+}$-based kagome magnet near percolation threshold, by elucidating the interplay between geometrical frustration, quenched disorder \cite{schmidt2017spin}, and magnetic anisotropy in governing low-energy spin dynamics.

Herein, we present our thermodynamic and $\mu$SR results on the kagome antiferromagnet K$_2$Co$_2$Mg$_3$Si$_{12}$O$_{30}$ henceforth KCMSO, in which tetrahedrally coordinated Co$^{2+}$ and Mg$^{2+}$ ions share the crystallographic 6\textit{f} sites due to the similar ionic radii with the ratio 2:1. Even with relatively weak antiferromagnetic exchange among the $\text{Co}^{2+}$ moments, ac susceptibility, specific heat, and zero-field $\mu\text{SR}$ reveal a dynamic ground state down to 50 mK, 109 mK, and 80 mK, respectively. The broad maxima in the zero-field specific heat and ac susceptibility at low temperature indicate the development of short-range spin correlations. The absence of complete decoupling of the local fields in the LF-$\mu$SR measurements provides evidence for persistent spin dynamics at 80 mK. KCMSO therefore represents a distinct platform for exploring the role of geometrical frustration and disorder for the experimental realization of a dynamic ground state.

\begin{figure}
    \centering
    \includegraphics[width=1\linewidth]{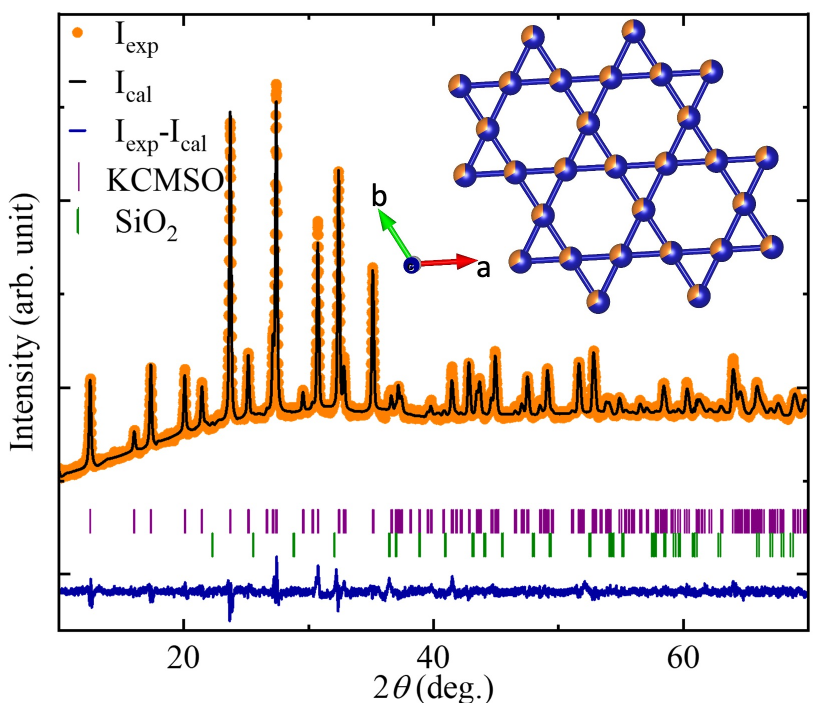}
    \caption{Rietveld refinement of the XRD pattern of polycrystalline KCMSO, obtained at room temperature. KCMSO crystallizes in a hexagonal crystal structure with space group $P6/mcc$. The tetragonal phase of SiO$_2$ was included to the refinement pattern to calculate the percentage of unreacted SiO$_2$, which was estimated to be $<1\%$ within the limits of experimental resolution. The inset shows the arrangement of Co$^{2+}$ in a kagome spin lattice stacked along the $c-$axis.}
    \label{fig:1}
\end{figure}

KCMSO crystallizes in the hexagonal $P6/mcc$ structure with  $a=b= 10.215(5)$ \AA, $c= 14.154(1)$ \AA, $\alpha=\beta=90^\circ$ and $\gamma=120^\circ$, as suggested by Rietveld refinement of room-temperature powder X-ray diffraction pattern (see Fig. \ref{fig:1}). The refinement incorporates a minor ($<1$\%) unreacted non-magnetic SiO$_2$, that unlikely affects the overall magnetic properties of the material. The refined crystallographic parameters are provided in supplementary materials (SM)   \cite{SM}. The tetrahedrally coordinated Co$^{2+}$ and Mg$^{2+}$ occupy the 6$f$ site in a 2:1 ratio (see the inset of Fig \ref{fig:1}), constituting a kagome lattice with a nominal Co$^{2+}$ occupancy slightly above the ideal kagome site-percolation threshold ($\approx 65\%$) \cite{keren2000magnetic}. The nearest-neighbor in-plane exchange interactions are likely mediated through the MgO$_6$ octahedra along the (Co/Mg)–O–Mg–O–(Co/Mg) exchange pathway. Co--Mg antisite disorder redistributes magnetic Co$^{2+}$ and nonmagnetic Mg$^{2+}$ ions between crystallographic sites and may consequently modify the local crystal fields and magnetic exchange pathways.

\begin{figure*}[t]
    \centering
    \includegraphics[width=1\linewidth]{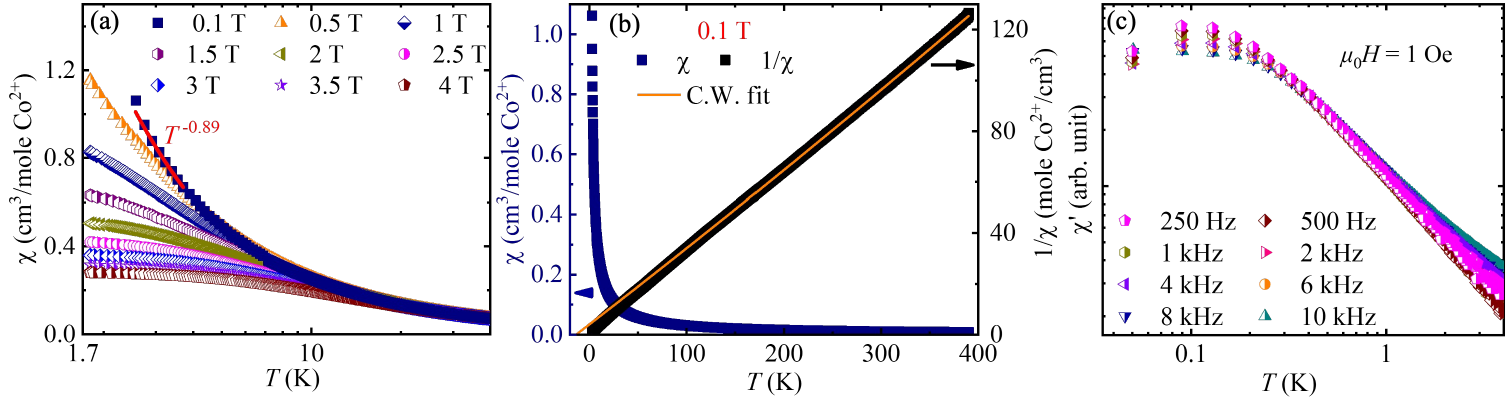}
    \caption{(a) Temperature dependence of dc magnetic susceptibility in various fields down to 1.8 K on semi-log scale. The red solid line indicates $T^{-0.89}$ fitting to the 0.1 T susceptibility. (b) Temperature dependence of susceptibility at 0.1 T. Right panel: Curie-Weiss fit to the inverse susceptibility recorded at 0.1 T. The black circles represent the inverse susceptibility and the orange line denotes the Curie-Weiss fit above 150 K. (c) Temperature dependence of the real component of ac susceptibilities at various frequencies with an applied ac field of 1 Oe.}
    \label{fig:2}
\end{figure*}

The temperature-dependent magnetic susceptibility shows no anomaly down to 1.8 K (see Fig. \ref{fig:2}), while the overlapping ZFC and FC curves at 100 Oe indicate the absence of spin freezing (see SM \cite{SM}). The suppression of the low-temperature susceptibility with increasing field likely reflects the progressive polarization of Co$^{2+}$ moments \cite{PhysRevB.76.132411}. At low temperatures, the temperature dependence of magnetic susceptibility $\chi(T)$ recorded at an applied magnetic field of 0.1 T follows a a sub-Curie power-law behavior $\chi(T) \sim T^{-0.89\pm0.01}$, possibly associated with a random distribution of exchange interactions expected in a random singlet state \cite{PhysRevB.110.134412,w6j5-ljfj}. A Curie-Weiss fit of the magnetic susceptibility in the temperature range 150 K $\leq T \leq$ 390 K yields \(\theta_{\rm CW}=-13.5(4)\) K and \(\mu_{\rm eff}=5.2(1)\,\mu_B\). The enhanced moment reflects the contribution from spin-orbit coupling of Co\(^{2+}\) \cite{PhysRevB.106.214421}. 

The temperature dependence of the real component of ac susceptibility down to 50 mK at an ac field of 1 Oe, obtained at various frequencies, is shown in Fig. \ref{fig:2} (c). The appearance of a broad maximum around 150 mK indicates the presence of short-range spin correlations \cite{w6j5-ljfj}. Further, the absence of shifting of the broad maximum with increasing the frequency suggests the absence of frozen spins. The large frustration parameter, $f=|\theta_\text{CW}|/T_\text{N} > 270$ indicates a highly frustrated ground state in the system. 
\begin{figure*}[htbp]
    \centering
    \includegraphics[width=1\linewidth]{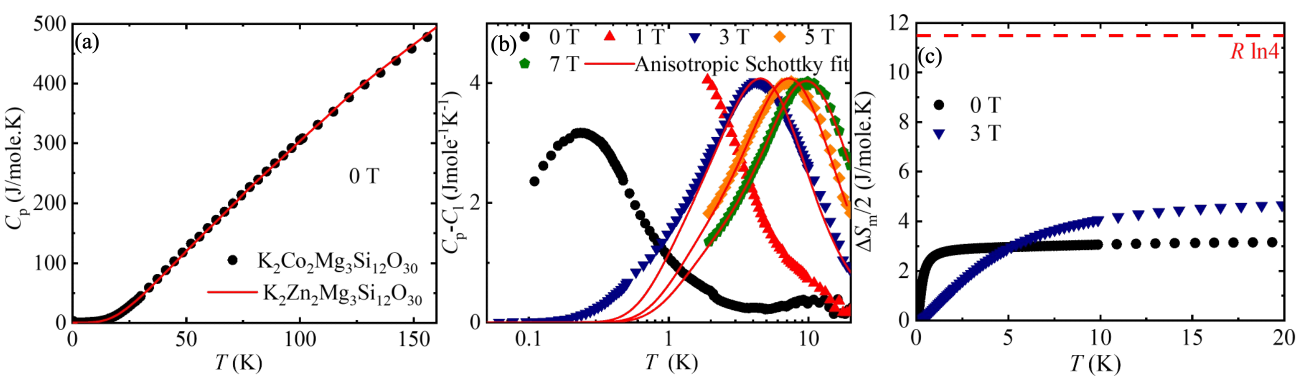}
    \caption{(a) Temperature dependence of zero field specific heat. The red solid line represents the as-measured specific heat of nonmagnetic analogue K$_2$Zn$_2$Mg$_3$Si$_{12}$O$_{30}$ for the subtraction of lattice contribution. (b) Temperature dependence of magnetic specific heat at different fields after subtracting the specific heat of KZMSO. The red solid lines represent the anisotropic two-level Schottky expression (see SM \cite{SM}). (c) Magnetic entropy per Co$^{2+}$ at 0 T and 3 T. The red dashed line denotes the expected entropy released for a $S=3/2$ system.}
    \label{fig:4}
\end{figure*}

Figure \ref{fig:4}(a) depicts the zero-field specific heat in the range $0.09~ \text{K} \leq T \leq 160 ~\text{K} $. In order to subtract the lattice contribution, the specific heat of the non-magnetic isostructural material K$_2$Zn$_2$Mg$_3$Si$_{12}$O$_{30}$(KZMSO) was measured in the range 2 K $\leq T \leq$ 160 K. To estimate the specific heat below 2 K, the as-measured low-temperature specific heat of KZMSO was fitted with  $\beta T^3$, with $\beta \approx 0.0016(5)$ Jmole$^{-1}$K$^{-4}$ and extrapolated down to 0 K. The specific heat for fields 0 T $\leq\mu_0H \leq$ 7 T, after the subtraction of the lattice contribution are represented in Fig \ref{fig:4}(b).  The absence of $\lambda$-like anomaly in zero-field specific heat observed down to 109 mK, indicats the absence of long-range magnetic order despite a Curie-Weiss temperature of $-$13.5 K. Instead, the specific heat exhibits a broad maximum around 200 mK, most likely attributed to the onset of short-range spin correlations, in reasonable agreement with the real component of ac-susceptibility. A second, much weaker broad feature appears around 10 K and is likely associated with thermal population of excited crystal-field states.  The specific heat measured at 3 T exhibits a broad maximum that shifts to higher temperatures with increasing magnetic field, suggesting Zeeman splitting of the low-lying Co$^{2+}$ energy levels. Since CEF splitting is essentially a single-ion effect, both the interacting Co$^{2+}$ moments constituting the kagome network and the orphan Co$^{2+}$ spins arising from structural disorder may contribute to the observed Schottky anomaly \cite{azamat2011epr}. Attempts to describe the broad maxima using a simple two-level Schottky model were unsuccessful; instead, the data are well reproduced by a modified, powder-averaged anisotropic Schottky model (see SM \cite{SM} for details of the contributions to the Schottky response) \cite{eremina1997specific,hejtmanek2013phase,PhysRevB.111.155148,PhysRevB.95.144419}. Although the precise zero-field energy-level scheme remains unresolved, the application of a magnetic field can lift the degeneracy of the spin states through Zeeman splitting \cite{lu2017rapid,piwowarska2019origin}. The lowest two excitation levels potentially give rise to an anisotropic two-level Schottky anomaly, considering the large separation of the higher energy level from the ground state. As the Schottky model assumes independent Zeeman levels and neglects intersite exchange interactions, it may not fully capture the broad maxima \cite{PhysRevB.107.174419,PhysRevB.90.014403}. 

To quantify the magnetic entropy associated, entropy released per Co$^{2+}$ was calculated by integrating $C_\text{m}/T$ from the lowest measured temperature upto 20 K as shown in Fig. \ref{fig:4}(c). The entropy released, around 3.1 J/mole.K per Co$^{2+}$, accounts for 27\% of that correponding to a $S=3/2$ state in zero field. The reduced entropy may arise as the broad maximum is not fully captured down to the lowest measured temperature and/or the presence of short-range spin correlations, owing to the effect of frustration \cite{1fqr-7njx,PhysRevB.109.024427}. It may be noted that  Co/Mg site disorder is unavoidable in KCMSO  and can influence the Co$^{2+}$-Co$^{2+}$ exchange pathways and the underlying magnetic ground state.

\begin{figure*}[t]
      \centering
      \includegraphics[width=1\linewidth]{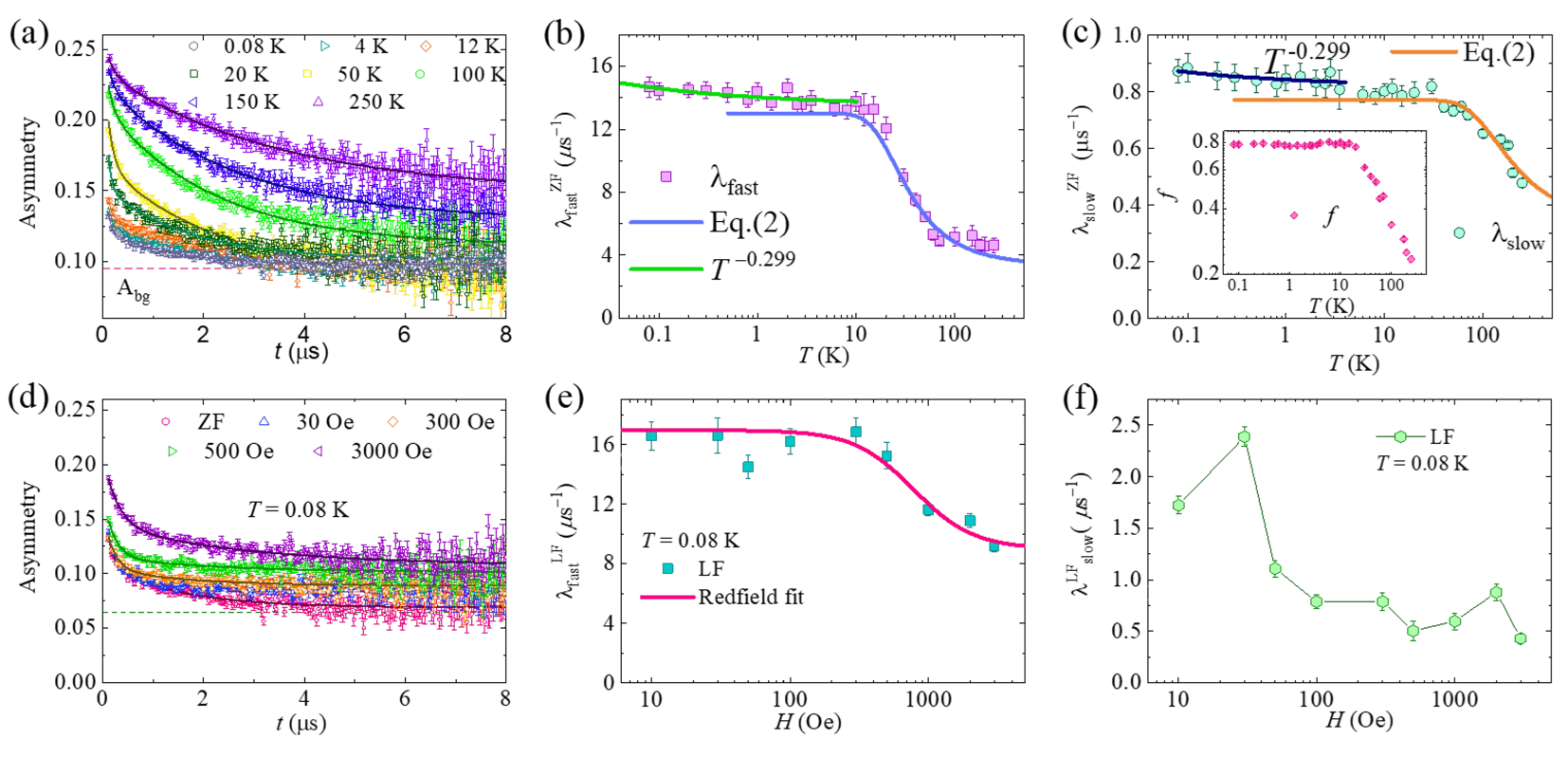}
      \caption{\label{ZF}(a) Zero-field muon spin asymmetry at selected temperatures. (b) Temperature dependence of the fast   muon spin relaxation rate. (c) Temperature dependence of the slow muon spin relaxation rate. The navy line indicates the powerlaw dependence at low temperatures. The bottom inset shows the temperature dependence of the fraction of the first component, whereas the slow component varies as 1-$f$. (d) Time evolution of the muon spin asymmetry in several longitudinal fields at $T= 0.08$ K. (e) Longitudinal-field dependence of the fast muon-spin relaxation rate; the corresponding slow relaxation rate is shown in panel (f).  }
      \label{fig:placeholder}
  \end{figure*}

  To investigate the low–energy spin dynamics of KCMSO, the ZF-$\mu$SR measurements were carried out on powder samples down to $T=0.08\ \mathrm{K}$. Figure~\ref{ZF}(a) shows representative ZF-$\mu$SR spectra at various temperatures.  At high temperatures, the muon spin asymmetry decays slowly, exhibiting a two–component form, with a fast component at early times and a more slowly relaxing component at longer times.  Upon cooling below about $50\ \mathrm{K}$, the fast initial relaxation becomes increasingly pronounced. At $T=$ 0.08 K, the muon spin polarization decays rapidly within the first 0.2 $\mu$s, followed by a slowly relaxing tail at later times.  The absence of coherent oscillations implies a lack of static long–range magnetic order down to atleast $0.08\ \mathrm{K}$. Moreover, we do not observe the characteristic one‑third tail of the asymmetry at long times, which rules out the presence of  conventional spin‑freezing in the present system~\cite{le2011muon}. The ZF-$\mu$SR spectra were fitted using a two–component exponential relaxation function
\begin{equation}\label{ZFASY}
A_{\rm ZF}(t) =A_{0}[f\,\exp\!\left(-\lambda_{\rm fast}^{\rm ZF}\,t\right)+\bigl(1-f\bigr)\exp\!\left(-\lambda_{\rm slow}^{\rm ZF}\,t\right)]+A_{\rm bg},
\end{equation}
  where $\lambda_{\rm fast}^{\rm ZF}$ and $\lambda_{\rm slow}^{\rm ZF}$ are the fast and slow muon–spin relaxation rates, $f$ is the fraction of the fast component, $A_{0}$ represents the initial asymmetry, and $A_{\rm bg}$ accounts for muons stopping outside the magnetic sample.

  Fig.~\ref{ZF}(b) presents the temperature dependence of $\lambda_{\rm fast}^{\rm ZF}(T)$.  Above $\sim 100\ \mathrm{K}$, $\lambda_{\rm fast}^{\rm ZF}$ is nearly constant. Below this temperature, it gradually increases upon cooling and rises slightly below about 20 K. As reflected from the $|\theta_\text{CW}| \approx$13.5 K, this $T$-dependent behavior of $\lambda_\text{fast}$ suggests that spin correlations do not play a dominant role above 20 K; instead, it reflects thermally activated crystal–field excitations. In such cases at high temperatures, the fast relaxation rate \(\lambda_{\rm fast}^{\rm ZF}(T)\) can be described by the phenomenological expression~\cite{orbach1961spin,l93vf576,lancaster2004muons}
  \begin{equation}
  \lambda^{-1}(T) = \lambda_{0}^{-1} + a\,\exp\!\Bigl[ - E_{\rm fast}^{\rm A} / (k_{\mathrm{B}}\,T) \Bigr],
  \label{AC}
  \end{equation}
  which accounts for a thermally activated gap between the lowest and the first excited crystal field level. Here, \(\lambda_{0}\) and \(a\) are temperature‑independent constants. Fitting the temperature‑dependent \(\lambda_{\rm fast}^{\rm ZF}(T)\) data above \(20\,\mathrm{K}\) with Eq.~(\ref{AC}) (blue solid line in Fig.~\ref{ZF}(b)) yields an activation energy \(E_{\rm fast}^{\rm A} \approx 53\,\mathrm{K}\).
 On the other hand, the weak temperature dependence of $\lambda_{\rm fast}^{\rm ZF}$
below 20 K suggests that the persistent spin fluctuations are accompanied by relatively weak exchange interactions between the 
 Co$^{2+}$ ions. Furthermore, this weak temperature dependence follows a $T^{-0.299(8)}$ power-law (green solid line in Fig.~\ref{ZF}(b)), a characteristic feature frequently observed in disordered systems hosting random singlets~\cite{PhysRevLett.126.037201}. This exponent falls within the two-dimensional random-singlet scaling framework, where the imaginary spin correlations obey $G_0(\tau)\propto \tau^{-2/z}$, where $\tau$ is the imaginary time separation, leading to a muon relaxation rate $\lambda_{\mathrm{fast}} \propto T^{-\left(1-\frac{2}{z}\right)}$. The fitted exponent $\alpha=0.299$ (see Fig. \ref{ZF}(b)) corresponds to a dynamic exponent $z \approx$2.85, indicating two dimensional random-singlet regime \cite{PhysRevLett.126.037201,PhysRevX.8.041040}.
 
 Shown in Fig.~\ref{ZF}(c) is the temperature dependence of the slow relaxation rate $\lambda_{\rm slow}^{\rm ZF}$, which exhibits  plateau-like behavior below $\sim$ 20 K, similar to that observed for $\lambda_{\rm fast}^{\rm ZF}$. The power-law like increase similar to $\lambda_\text{fast}^\text {ZF}$ at low temperature corresponds to the disorder-induced distribution of exchange interactions of Co$^{2+}$ moments. However, above 20 K,  the temperature dependence of \(\lambda_{\rm slow}^{\rm ZF}\) is less steep than that of \(\lambda_{\rm fast}^{\rm ZF}\), again pointing to thermally activated crystal-field excitations. Fitting the data with Eq.~\ref{AC} (orange solid line in Fig.~\ref{ZF}(c)) gives an activation gap \(E_{\rm slow}^{\rm A} \approx 224\,\mathrm{K}\), corresponding to another crystal field excitation gap above the low-energy manifold \cite{PhysRevB.106.014409,cho2021studies}.\\
 
 Phonon-assisted Orbach processes from these excited states back to the 
 ground-state provide two relaxation channels~\cite{PhysRevB.106.014409}. Two relaxation rates $\lambda_\text{fast}$ and $\lambda_\text{slow}$ in ZF $\mu$SR can originate from the CEF excitations involving the ground state and the first and second excited states, respectively \cite{PhysRevB.106.014409,cho2021studies}. There is another possibility that a fraction of Co$^{2+}$ ions enter into the Mg$^{2+}$ site at the 4c Wyckoff position due to comparable ionic radii similar to what has been reported in Cu and Fe variants of KCMSO \cite{nguyen1980silicates}, similar to those observed in the disordered frustrated magnet Lu$_3$Sb$_3$Mn$_2$O$_{14}$ giving rise to two relaxation channels \cite{PhysRevB.107.214404}. Alternatively, $\mu^+$ might be stopping at two different sites, giving rise to different relaxation channels \cite{PhysRevB.100.144432}. However, the presence of Co$^{2+}$/Mg$^{2+}$ disorder and vacancies at the K$^{+1}$ site pose challenges for theoretical calculations of muon stopping sites. In Cu$_2$IrO$_3$, the temperature dependence of the relaxation fraction $f$ has been associated with the evolution of magnetic correlations accompanying the development of frozen moments \cite{PhysRevB.100.094418}. Similarly, in KCMSO, the temperature dependence of $f$ closely follows that of $\lambda_{\mathrm{fast}}$, suggesting that the redistribution of spectral weight between the two relaxation components may be associated with the changing contributions of CEF-mediated relaxation processes with temperature. Together with the activated temperature
dependences of the relaxation rates described by Eq.~(2), this
correspondence is consistent with CEF-assisted spin relaxation
contributing to the two observed relaxation components. The temperature dependence of the fast-component fraction
$f$ reflects a redistribution of spectral weight between these two relaxation channels within the $\mu$SR time window. As shown in the inset of Fig.~\ref{ZF}(c), $f$ remains nearly temperature independent ($\sim 0.8$) at low temperatures, indicating that the majority of muons experience a fluctuation spectrum that produces rapid depolarization. Such behavior is seen below $\sim$ 20 K in the ground state, where the fast relaxation component likely arises from quasistatic local fields, whereas the slow component originates from dynamic local fields; alternatively, both relaxation channels may be due to dynamic local fields associated with dynamical inhomogeneities of local moments \cite{PhysRevMaterials.3.074401,yang2024muon}. The dominant fast relaxation at low temperature leads to the steep decrease in the asymmetry within a short time scale, as observed in Fig. \ref{ZF}(a). \\
To distinguish these possibilities, we conducted LF‑$\mu$SR experiments, where the applied LFs can separate static from dynamic contributions by decoupling the muon spin from quasistatic local fields.  From the ZF fast relaxation rate 
$\lambda_{\rm fast}^{\rm ZF}$ $\approx$ 14.44 $\mu$s$^{-1}$, the width of the quasistatic local field distribution is estimated as 
$\Delta B$ =  $\lambda_{\rm fast}^{\rm ZF}$/$\gamma_{\mu}$ $\approx$ 170 Oe, where $\gamma_{\mu}$ = 2$\pi$ $\times$ 135.5 MHz/T is the muon gyromagnetic ratio. A complete decoupling of quasistatic local fields is usually expected at LFs about ten times larger that $\Delta B$, i.e., 1700 Oe. Figure \ref{ZF}(d) shows the muon‑spin asymmetry in several LFs at $T= 0.08$ K. The data were fitted using Eq. \ref{ZFASY} with a fixed fraction $f$ = 0.8.  With increasing field, the time dependence of the asymmetry evolves only slowly. Even at 3000 Oe, well above the estimated decoupling field (1700 Oe), there is partial reduction of the initial depolarization. This implies that the fast relaxation is dominated by dynamic spin fluctuations rather than quasistatic local fields. As seen in Fig.~\ref{ZF}(e), $\lambda_{\rm fast}^{\rm LF}$
exhibits a gradual reduction upon increasing the longitudinal field, which may indicate that low-energy spin excitations contribute to the fast relaxation channel and are progressively suppressed by the applied field~\cite{PhysRevLett.73.3306}. To further quantify this behavior, the field dependence of $\lambda_{\rm fast}^{\rm LF}$ was modeled using the Redfield function 
$\lambda_{\rm LF}(H_{\rm LF})=\frac{2\gamma_{\mu}^{2}B_{\rm loc}^{2}\nu_{e}}{\gamma_{\mu}^{2}H_{\rm LF}^{2}+\nu_{e}^{2}} +\lambda_{\rm 0D}^{\rm LF},$ 
where $B_{\rm loc}$ indicates the  width of the fluctuating local fields at the muon sites, $\nu_{e}$ represents the electron spin fluctuation frequency, and the field-independent term $\lambda_{\rm 0D}^{\rm LF}$ refers to a phenomenological field-independent residual term. As shown by the solid line in Fig.~\ref{ZF}(e), the Redfield model reproduces the experimental data well, yielding $\nu_{e} \approx 66.1$~MHz, $B_{\rm loc} \approx 190.6$~Oe, and $\lambda_{\rm 0D}^{\rm LF} \approx 9.01~\mu\mathrm{s}^{-1}$. The obtained parameters satisfy the relation $\gamma_{\mu} B_{\rm loc} \ll \nu_{e}$, implying that the spin correlations reside in the fast-fluctuating motional narrowing limit.
 Conversely, the non-monotonic behavior of $\lambda_{\rm slow}^{\rm LF}$ with a maximum around $30$~Oe (see Fig. \ref{ZF} (f)) followed by a decrease at higher fields, suggests that relaxation likely stems from a combination of nuclear spins coupled to electrons and weakly interacting local moments. Such a peak may arise when the Zeeman splitting matches the nuclear energy level splitting due to the level crossing resonance, as observed in \cite{berlie2022muon,PhysRevB.43.3284,pratt1997zero,PhysRevLett.56.181,PhysRevB.35.2079}. The persistence of relaxation under longitudinal fields indicates fluctuating local magnetic fields down to 80 mK. Although this behavior is consistent with electronic spin dynamics, the present measurements do not independently exclude contributions from muon hopping or trapping due to K$^{+}$ vacancies and antisite disorder. Temperature-dependent longitudinal-field measurements and a comparison with a nonmagnetic reference can distinguish these possibilities \cite{PhysRevB.87.184427}.

In summary, KCMSO realizes a disordered ground state in Co$^{2+}$-based kagome antiferromagnet with the absence of long-range order detected down to 109 mK, 80 mK and 50 mK in specific heat, ZF-$\mu$SR, and ac susceptibility, respectively. The power-law behavior in the susceptibility and the muon spin relaxation rate  at low temperatures is consistent with a disorder-induced distribution of low-energy magnetic excitations. A broad maximum in the ac susceptibility and zero-field magnetic specific heat further indicates the development of short-range spin correlations, while longitudinal-field $\mu$SR measurements demonstrate persistent spin dynamics down to 80 mK in this kagome antiferromagnet. Taken together, these findings identify KCMSO as a promising candidate for disordered Co$^{2+}$-based kagome antiferromagnet exhibiting dynamic ground state down to 50 mK. Further investigations using inelastic neutron scattering or electron spin resonance on single crystals may provide insights into the possible formation of low-energy doublets, which is beyond the scope of the present work.

     \textit{Acknowledgements}: P.K. acknowledges the funding by the Anusandhan  National Research Foundation (ANRF), Department of Science and Technology, India through Research Grants. The work at SKKU was supported by the National Research Foundation
    (NRF) of Korea (Grant no. RS-2023-00209121, 2020R1A5A1016518).

\textit{Data Availability}: The data that support the findings of the current study are available from the corresponding author upon reasonable request. The $\mu$SR
data presented in this article are openly accessible in
Ref.\cite{ISISdatabase}.



\bibliography{comgsi}

@article{khatua2023experimental,
  title={Experimental signatures of quantum and topological states in frustrated magnetism},
  author={Khatua, J and Sana, B and Zorko, A and Gomil{\v{s}}ek, M and Sethupathi, K and Rao, MS Ramachandra and Baenitz, M and Schmidt, B and Khuntia, P},
  journal={Physics Reports},
  volume={1041},
  pages={1--60}, 
  year={2023},
  publisher={Elsevier},
doi={https://doi.org/10.1016/j.physrep.2023.09.008},
url={https://www.sciencedirect.com/science/article/abs/pii/S037015732300306X}
}

@article{balents2010spin,
  title={Spin liquids in frustrated magnets},
  author={Balents, Leon},
  journal={nature},
  volume={464},
  number={7286},
  pages={199--208},
  year={2010},
  publisher={Nature Publishing Group UK London},
doi={https://doi.org/10.1038/nature08917},
url={https://www.nature.com/articles/nature08917}
}

@book{lacroix_introduction_2011,
	edition = {1},
	series = {Springer {Series} in {Solid}-{State} {Sciences}},
	title = {Introduction to {Frustrated} {Magnetism}: {Materials}, {Experiments}, {Theory}},
	isbn = {978-3-642-10588-3},
	publisher = {Springer Berlin, Heidelberg},
	author = {Lacroix, Claudine and Mendels, Philippe and Mila, Frédéric},
	year = {2011},
}

@book{diep_frustrated_2020,
	address = {New Jersey London Singapore Beijing Shanghai Hong Kong Taipei Chennai Tokyo},
	edition = {3rd edition},
	title = {Frustrated spin systems},
	isbn = {9789811214134},
	
	publisher = {World Scientific},
	author = {Diep, Hung The},
	year = {2020}
}

@article{anderson1973resonating,
  title={Resonating valence bonds: A new kind of insulator?},
  author={Anderson, Philip W},
  journal={Materials Research Bulletin},
  volume={8},
  number={2},
  pages={153--160},
  year={1973},
  publisher={Elsevier},
doi={https://doi.org/10.1016/0025-5408(73)90167-0},
url={https://www.sciencedirect.com/science/article/abs/pii/0025540873901670}
}

@article{PhysRevB.106.214421,
  title = {Perfect kagome-lattice antiferromagnets with ${J}_{\mathrm{eff}}=\frac{1}{2}$: The {Co$^{2+}$} analogs of the copper minerals volborthite and vesignieite},
  author = {Haraguchi, Yuya and Ohnoda, Takehiro and Matsuo, Akira and Kindo, Koichi and Katori, Hiroko Aruga},
  journal = {Physical Review B},
  volume = {106},
  issue = {21},
  pages = {214421},
  numpages = {8},
  year = {2022},
  month = {Dec},
  publisher = {American Physical Society},
  doi = {10.1103/PhysRevB.106.214421},
  url = {https://link.aps.org/doi/10.1103/PhysRevB.106.214421}
}

@article{PhysRevB.65.144432,
  title = {Order-to-disorder transition in the $\mathrm{XY}$-like quantum magnet {Cs$_2$CoCl$_4$} induced by noncommuting applied fields},
  author = {Kenzelmann, M. and Coldea, R. and Tennant, D. A. and Visser, D. and Hofmann, M. and Smeibidl, P. and Tylczynski, Z.},
  journal = {Physical Review B},
  volume = {65},
  issue = {14},
  pages = {144432},
  numpages = {14},
  year = {2002},
  month = {Apr},
  publisher = {American Physical Society},
  doi = {10.1103/PhysRevB.65.144432},
  url = {https://link.aps.org/doi/10.1103/PhysRevB.65.144432}
}

@article{PhysRevLett.126.037201,
  title = {Extreme Suppression of Antiferromagnetic Order and Critical Scaling in a Two-Dimensional Random Quantum Magnet},
  author = {Hong, Wenshan and Liu, Lu and Liu, Chang and Ma, Xiaoyan and Koda, Akihiro and Li, Xin and Song, Jianming and Yang, Wenyun and Yang, Jinbo and Cheng, Peng and Zhang, Hongxia and Bao, Wei and Ma, Xiaobai and Chen, Dongfeng and Sun, Kai and Guo, Wenan and Luo, Huiqian and Sandvik, Anders W. and Li, Shiliang},
  journal = {Physical Review Letters},
  volume = {126},
  issue = {3},
  pages = {037201},
  numpages = {7},
  year = {2021},
  month = {Jan},
  publisher = {American Physical Society},
  doi = {10.1103/PhysRevLett.126.037201},
  url = {https://link.aps.org/doi/10.1103/PhysRevLett.126.037201}
}

@book{le2011muon,
  title={Muon spin rotation, relaxation, and resonance: applications to condensed matter},
  author={Le Yaouanc, Alain and De Reotier, Pierre Dalmas},
 vol={147},
  year={2011},
  publisher={Oxford University Press, Oxford, vol= 147}
}

@article{PhysRevLett.73.3306,
  title = {Spin Fluctuations in Frustrated Kagom\'e Lattice System {SrCr$_8$Ga$_4$O$_{19}$} Studied by Muon Spin Relaxation},
  author = {Uemura, Y. J. and Keren, A. and Kojima, K. and Le, L. P. and Luke, G. M. and Wu, W. D. and Ajiro, Y. and Asano, T. and Kuriyama, Y. and Mekata, M. and Kikuchi, H. and Kakurai, K.},
  journal = {Physical Review Letters},
  volume = {73},
  issue = {24},
  pages = {3306--3309},
  numpages = {0},
  year = {1994},
  month = {Dec},
  publisher = {American Physical Society},
  doi = {10.1103/PhysRevLett.73.3306},
}

@misc{ISISdatabase,
note= {Suheon Lee et al; (2025): Disorder-driven quantum spin liquid-like state in the kagome antiferromagnet \ce{K2Mg3Co2Si12O30}, STFC ISIS Neutron and Muon Source, \textcolor{blue}{https://doi.org/10.5286/ISIS.E.RB2510134}},
 }

@article{PhysRevB.106.014409,
  title = {Spin excitations in the quantum dipolar magnet {Yb(BaBO$_3$)$_3$}},
  author = {Jiang, C. Y. and Yang, Y. X. and Gao, Y. X. and Wan, Z. T. and Zhu, Z. H. and Shiroka, T. and Chen, C. S. and Wu, Q. and Li, X. and Jiao, J. C. and Chen, K. W. and Bao, Y. and Tian, Z. M. and Shu, L.},
  journal = {Physical Review B},
  volume = {106},
  issue = {1},
  pages = {014409},
  numpages = {7},
  year = {2022},
  month = {Jul},
  publisher = {American Physical Society},
  doi = {10.1103/PhysRevB.106.014409},
  url = {https://link.aps.org/doi/10.1103/PhysRevB.106.014409}
}

@article{l93vf576,
  title = {Spin Dynamics in the Dirac \text{U}(1) Spin Liquid {YbZn$_2$GaO$_5$}},
  author = {Wu, Hank C. H. and Pratt, Francis L. and Huddart, Benjamin M. and Chatterjee, Dipranjan and Goddard, Paul A. and Singleton, John and Prabhakaran, D. and Blundell, Stephen J.},
  journal = {Physical Review Letters},
  volume = {135},
  issue = {4},
  pages = {046704},
  numpages = {8},
  year = {2025},
  month = {Jul},
  publisher = {American Physical Society},
  doi = {10.1103/l93v-f576},
  url = {https://link.aps.org/doi/10.1103/l93v-f576}
}

@article{PhysRevB.109.024427,
  title = {Magnetic properties and spin dynamics in the spin-orbit driven ${J}_{\mathrm{eff}}=\frac{1}{2}$ triangular lattice antiferromagnet {Ba$_6$Yb$_2$Ti$_4$O$_{17}$}},
  author = {Khatua, J. and Bhattacharya, S. and Strydom, A. M. and Zorko, A. and Lord, J. S. and Ozarowski, A. and Kermarrec, E. and Khuntia, P.},
  journal = {Physical Review B},
  volume = {109},
  issue = {2},
  pages = {024427},
  numpages = {13},
  year = {2024},
  month = {Jan},
  publisher = {American Physical Society},
  doi = {10.1103/PhysRevB.109.024427},
  url = {https://link.aps.org/doi/10.1103/PhysRevB.109.024427}
}

@misc{SM,
  note = {See Supplementary Materials for experimental details supporting analysis and figures, submitted as part of this manuscript.}
}

@article{takagi2019concept,
  title={Concept and realization of Kitaev quantum spin liquids},
  author={Takagi, Hidenori and Takayama, Tomohiro and Jackeli, George and Khaliullin, Giniyat and Nagler, Stephen E},
  journal={Nature Reviews Physics},
  volume={1},
  number={4},
  pages={264--280},
  year={2019},
  publisher={Nature Publishing Group UK London},
  doi={https://doi.org/10.1038/s42254-019-0038-2},
  url={https://www.nature.com/articles/s42254-019-0038-2}
}

@article{PhysRevB.73.214446,
  title = {Magnetic structure and spin waves in the Kagom\'e jarosite compound {KFe$_3$(SO$_4$)$_2$(OH)$_6$}},
  author = {Yildirim, T. and Harris, A. B.},
  journal = {Physical Review B},
  volume = {73},
  issue = {21},
  pages = {214446},
  numpages = {24},
  year = {2006},
  month = {Jun},
  publisher = {American Physical Society},
  doi = {10.1103/PhysRevB.73.214446},
  url = {https://link.aps.org/doi/10.1103/PhysRevB.73.214446}
}

@article{PhysRevB.111.094408,
  title = {Magnetism in the ${J}_{\mathrm{eff}}=\frac{1}{2}$ kagome antiferromagnet {Nd$_3$BWO$_9$}: Thermodynamics, nuclear magnetic resonance, muon spin resonance, and inelastic neutron scattering studies},
  author = {Yadav, A. and Elghandour, A. and Arh, T. and Adroja, D. T. and Le, M. D. and Stenning, G. B. G. and Aouane, M. and Luther, S. and Hotz, F. and Hicken, T. J. and Luetkens, H. and Zorko, A. and Klingeler, R. and Khuntia, P.},
  journal = {Physical Review B},
  volume = {111},
  issue = {9},
  pages = {094408},
  numpages = {16},
  year = {2025},
  month = {Mar},
  publisher = {American Physical Society},
  doi = {10.1103/PhysRevB.111.094408},
  url = {https://link.aps.org/doi/10.1103/PhysRevB.111.094408}
}

@article{khuntia2020gapless,
  title={Gapless ground state in the archetypal quantum kagome antiferromagnet {ZnCu$_3$(OH)$_6$Cl$_2$}},
  author={Khuntia, P and Vel{\'a}zquez, Matias and Barth{\'e}lemy, Quentin and Bert, Fabrice and Kermarrec, Edwin and Legros, A and Bernu, Bernard and Messio, L and Zorko, Andrej and Mendels, P},
  journal={Nature Physics},
  volume={16},
  number={4},
  pages={469--474},
  year={2020},
  publisher={Nature Publishing Group UK London},
  doi={https://doi.org/10.1038/s41567-020-0792-1},
  url={https://www.nature.com/articles/s41567-020-0792-1}
}

@article{nguyen1980silicates,
  title={Silicates synth{\'e}tiques {\`a} structure milarite},
  author={Nguyen, Ninh and Choisnet, Jacques and Raveau, Bernard},
  journal={Journal of Solid State Chemistry},
  volume={34},
  number={1},
  pages={1--9},
  year={1980},
  publisher={Elsevier},
  doi={https://doi.org/10.1016/0022-4596(80)90395-3},
  url={https://www.sciencedirect.com/science/article/abs/pii/0022459680903953}
}

@article{decaroli2015c4h12n2,
  title={{(C$_4$H$_{12}$N$_2$)[CoCl$_4$]}: tetrahedrally coordinated {Co$^{2+}$} without the orbital degeneracy},
  author={Decaroli, C and Arevalo-Lopez, AM and Woodall, CH and Rodriguez, EE and Attfield, JP and Parker, SF and Stock, C},
  journal={Structural Science},
  volume={71},
  number={1},
  pages={20--24},
  year={2015},
  publisher={International Union of Crystallography},
  doi={https://doi.org/10.1107/S2052520614024809},
  url={https://journals.iucr.org/paper?s2052520614024809}
}

@article{PhysRevB.110.134412,
  title = {Possible realization of a randomness-driven quantum disordered state in the {Sr$_3$CuTa$_2$O$_9$}},
  author = {Sana, B. and Barik, M. and Lee, S. and Jena, U. and Baenitz, M. and Sichelschmidt, J. and Luther, S. and K\"uhne, H. and Sethupathi, K. and Rao, M. S. Ramachandra and Choi, K. Y. and Khuntia, P.},
  journal = {Physical Review B},
  volume = {110},
  issue = {13},
  pages = {134412},
  numpages = {11},
  year = {2024},
  month = {Oct},
  publisher = {American Physical Society},
  doi = {10.1103/PhysRevB.110.134412},
  url = {https://link.aps.org/doi/10.1103/PhysRevB.110.134412}
}

@article{w6j5-ljfj,
  title = {Spin liquid state in the three dimensional pyrochlore-like frustrated magnet {MgCrGaO$_4$}},
  author = {Jena, U. and Kundu, S. and Lee, Suheon and Faure, Q. and Damay, F. and Rols, S. and Berlie, Adam and Petit, S. and Choi, Kwang-Yong and Khuntia, P.},
  journal = {Physical Review B},
  volume = {113},
  issue = {10},
  pages = {L100404},
  numpages = {7},
  year = {2026},
  month = {Mar},
  publisher = {American Physical Society},
  doi = {10.1103/w6j5-ljfj},
  url = {https://link.aps.org/doi/10.1103/w6j5-ljfj}
}

@article{1fqr-7njx,
  title = {Magnetic properties of the ${J}_{\text{eff}}=\frac{1}{2}$ based frustrated triangular lattice antiferromagnet {Ba$_4$YbReWO$_{12}$}},
  author = {Barik, M. and Khatua, J. and Kim, Suyoung and Mun, Eundeok and Lee, Suheon and Hitti, Bassam and Morris, Gerald D. and Choi, Kwang-Yong and Khuntia, P.},
  journal = {Physical Review B},
  volume = {113},
  issue = {2},
  pages = {024434},
  numpages = {13},
  year = {2026},
  month = {Jan},
  publisher = {American Physical Society},
  doi = {10.1103/1fqr-7njx},
  url = {https://link.aps.org/doi/10.1103/1fqr-7njx}
}

@article{khatua2022signature,
  title={Signature of a randomness-driven spin-liquid state in a frustrated magnet},
  author={Khatua, J and Gomil{\v{s}}ek, M and Orain, JC and Strydom, AM and Jagli{\v{c}}i{\'c}, Z and Colin, CV and Petit, S and Ozarowski, A and Mangin-Thro, L and Sethupathi, K and others},
  journal={Communications Physics},
  volume={5},
  number={1},
  pages={99},
  year={2022},
  publisher={Nature Publishing Group UK London},
  doi={https://doi.org/10.1038/s42005-022-00879-2},
  url={https://www.nature.com/articles/s42005-022-00879-2}
}

@article{PhysRevB.28.3904,
  title = {Neutron scattering study of a one-dimensional $\mathrm{XY}$ antiferromagnet {Cs$_2$CoCl$_4$}},
  author = {Yoshizawa, H. and Shirane, G. and Shiba, H. and Hirakawa, K.},
  journal = {Physical Review B},
  volume = {28},
  issue = {7},
  pages = {3904--3908},
  numpages = {0},
  year = {1983},
  month = {Oct},
  publisher = {American Physical Society},
  doi = {10.1103/PhysRevB.28.3904},
  url = {https://link.aps.org/doi/10.1103/PhysRevB.28.3904}
}

@article{kimchi2018scaling,
  title={Scaling and data collapse from local moments in frustrated disordered quantum spin systems},
  author={Kimchi, Itamar and Sheckelton, John P and McQueen, Tyrel M and Lee, Patrick A},
  journal={Nature communications},
  volume={9},
  number={1},
  pages={4367},
  year={2018},
  publisher={Nature Publishing Group UK London},
  doi={https://doi.org/10.1038/s41467-018-06800-2},
  url={https://www.nature.com/articles/s41467-018-06800-2}
}

@article{PhysRevB.107.174419,
  title = {Magnetic phase diagram in the three-dimensional triangular-lattice antiferromagnet {Sr$_3$CoTa$_2$O$_9$} with small easy-axis anisotropy},
  author = {Nishizawa, Iori and Kurita, Nobuyuki and Tanaka, Hidekazu and Goto, Takayuki},
  journal = {Physical Review B},
  volume = {107},
  issue = {17},
  pages = {174419},
  numpages = {11},
  year = {2023},
  month = {May},
  publisher = {American Physical Society},
  doi = {10.1103/PhysRevB.107.174419},
  url = {https://link.aps.org/doi/10.1103/PhysRevB.107.174419}
}

@article{PhysRevB.90.014403,
  title = {Magnetic phase diagram of the $S=\frac{1}{2}$ triangular-lattice Heisenberg antiferromagnet {Ba$_3$CoNb$_2$O$_9$}},
  author = {Yokota, Kazuya and Kurita, Nobuyuki and Tanaka, Hidekazu},
  journal = {Physical Review B},
  volume = {90},
  issue = {1},
  pages = {014403},
  numpages = {6},
  year = {2014},
  month = {Jul},
  publisher = {American Physical Society},
  doi = {10.1103/PhysRevB.90.014403},
  url = {https://link.aps.org/doi/10.1103/PhysRevB.90.014403}
}

@article{PhysRevLett.116.107203,
  title = {Spin Liquid State in the 3D Frustrated Antiferromagnet {PbCuTe$_2$O$_6$}: NMR and Muon Spin Relaxation Studies},
  author = {Khuntia, P. and Bert, F. and Mendels, P. and Koteswararao, B. and Mahajan, A. V. and Baenitz, M. and Chou, F. C. and Baines, C. and Amato, A. and Furukawa, Y.},
  journal = {Physical Review Letters},
  volume = {116},
  issue = {10},
  pages = {107203},
  numpages = {5},
  year = {2016},
  month = {Mar},
  publisher = {American Physical Society},
  doi = {10.1103/PhysRevLett.116.107203},
  url = {https://link.aps.org/doi/10.1103/PhysRevLett.116.107203}
}

@article{PhysRevB.85.012402,
  title = {Short-range correlations and persistent spin fluctuations in the undistorted kagome lattice Ising antiferromagnet {Co$_3$Mg(OH)$_6$Cl$_2$}},
  author = {Fujihala, M. and Zheng, X. G. and Oohara, Y. and Morodomi, H. and Kawae, T. and Matsuo, Akira and Kindo, Koichi},
  journal = {Physical Review B},
  volume = {85},
  issue = {1},
  pages = {012402},
  numpages = {5},
  year = {2012},
  month = {Jan},
  publisher = {American Physical Society},
  doi = {10.1103/PhysRevB.85.012402},
  url = {https://link.aps.org/doi/10.1103/PhysRevB.85.012402}
}

@article{khuntia2019novel,
  title={Novel magnetism and spin dynamics of strongly correlated electron systems: Microscopic insights},
  author={Khuntia, P},
  journal={Journal of Magnetism and Magnetic Materials},
  volume={489},
  pages={165435},
  year={2019},
  publisher={Elsevier},
  doi={https://doi.org/10.1016/j.jmmm.2019.16543},
  url={https://www.sciencedirect.com/science/article/pii/S0304885319301830?casa_token=ZpYHTzvHFVEAAAAA:odmw1PHSuK42Gjxym6FVotC4FwGEoJvYbdSzvDSWORGedFe6bTRHVZv1yNpWkCM4ap8zzLognkdsgg}
}

@article{PhysRevB.93.140408,
  title = {Spin liquid state in the disordered triangular lattice {Sc$_2$Ga$_2$CuO$_7$} revealed by NMR},
  author = {Khuntia, P. and Kumar, R. and Mahajan, A. V. and Baenitz, M. and Furukawa, Y.},
  journal = {Physical Review B},
  volume = {93},
  issue = {14},
  pages = {140408(R)},
  numpages = {6},
  year = {2016},
  month = {Apr},
  publisher = {American Physical Society},
  doi = {10.1103/PhysRevB.93.140408},
  url = {https://link.aps.org/doi/10.1103/PhysRevB.93.140408}
}

@article{jena2025nature,
  title={The nature of low-temperature spin-freezing in frustrated Kitaev magnets},
  author={Jena, U and Khuntia, P},
  journal={Communications Materials},
  volume={6},
  number={1},
  pages={63},
  year={2025},
  publisher={Nature Publishing Group UK London},
  doi={https://doi.org/10.1038/s43246-025-00765-8},
  url={https://www.nature.com/articles/s43246-025-00765-8}
}

@article{arh2022ising,
  title={The Ising triangular-lattice antiferromagnet neodymium heptatantalate as a quantum spin liquid candidate},
  author={Arh, T and Sana, B and Pregelj, M and Khuntia, P and Jagli{\v{c}}i{\'c}, Z and Le, MD and Biswas, PK and Manuel, P and Mangin-Thro, L and Ozarowski, A and others},
  journal={Nature Materials},
  volume={21},
  number={4},
  pages={416--422},
  year={2022},
  publisher={Nature Publishing Group UK London},
  doi={https://doi.org/10.1038/s41563-021-01169-y},
  url={https://www.nature.com/articles/s41563-021-01169-y}
}

@article{PhysRevB.76.132411,
  title = {Low temperature magnetization of the $S=\frac{1}{2}$ kagome antiferromagnet {ZnCu$_3$(OH)$_6$Cl$_2$}},
  author = {Bert, F. and Nakamae, S. and Ladieu, F. and L'H\^ote, D. and Bonville, P. and Duc, F. and Trombe, J.-C. and Mendels, P.},
  journal = {Physical Review B},
  volume = {76},
  issue = {13},
  pages = {132411},
  numpages = {4},
  year = {2007},
  month = {Oct},
  publisher = {American Physical Society},
  doi = {10.1103/PhysRevB.76.132411},
  url = {https://link.aps.org/doi/10.1103/PhysRevB.76.132411}
}

@article{PhysRevX.8.041040,
  title = {Random-Singlet Phase in Disordered Two-Dimensional Quantum Magnets},
  author = {Liu, Lu and Shao, Hui and Lin, Yu-Cheng and Guo, Wenan and Sandvik, Anders W.},
  journal = {Phys. Rev. X},
  volume = {8},
  issue = {4},
  pages = {041040},
  numpages = {33},
  year = {2018},
  month = {Dec},
  publisher = {American Physical Society},
  doi = {10.1103/PhysRevX.8.041040},
  url = {https://link.aps.org/doi/10.1103/PhysRevX.8.041040}
}

@article{berlie2022muon,
  title={Muon--nitrogen quadrupolar level crossing resonance in a charge transfer salt},
  author={Berlie, Adam and Pratt, Francis L and Huddart, Benjamin M and Lancaster, Tom and Cottrell, Stephen P},
  journal={The Journal of Physical Chemistry C},
  volume={126},
  number={17},
  pages={7529--7534},
  year={2022},
  publisher={ACS Publications},
  doi={https://doi.org/10.1021/acs.jpcc.2c00617},
  url={https://pubs.acs.org/jpccck/article/126/17/7529/465334/Muon-Nitrogen-Quadrupolar-Level-Crossing-Resonance}
}

@article{PhysRevB.85.174435,
  title = {Magnetic-field-induced instability of the cooperative paramagnetic state in {Zn$_x$Co$_{4-x}$(OD)$_6$Cl$_2$}},
  author = {Dissanayake, S. E. and Chan, C. and Ji, S. and Lee, J. and Qiu, Y. and Rule, K. C. and Lake, B. and Green, M. and Hagihala, M. and Zheng, X. G. and Ng, T. K. and Lee, S.-H.},
  journal = {Physical Review B},
  volume = {85},
  issue = {17},
  pages = {174435},
  numpages = {6},
  year = {2012},
  month = {May},
  publisher = {American Physical Society},
  doi = {10.1103/PhysRevB.85.174435},
  url = {https://link.aps.org/doi/10.1103/PhysRevB.85.174435}
}

@article{yu2024low,
  title={Low-temperature magnetic properties of the {S}= 1/2 kagom{\'e} antiferromagnet {YCo$_3$(OH)$_{6.55}$Br$_{2.45}$}},
  author={Yu, Zhenwei and Liang, Hui and Wang, Yiyan and Li, Na and Sun, Yan and Wu, Dandan and Zhou, Ying and Ding, Zongling and Sun, Jin and He, Tianbo and others},
  journal={Journal of Physics: Condensed Matter},
  volume={36},
  number={49},
  pages={495602},
  year={2024},
  publisher={IOP Publishing},
  doi={10.1088/1361-648X/ad7434},
  url={https://iopscience.iop.org/article/10.1088/1361-648X/ad7434/meta}
}

@article{lancaster2004muons,
  title={Muons as a probe of magnetism in molecule-based low dimensional magnets},
  author={Lancaster, Tom and Blundell, Stephen J and Pratt, Francis L and Brooks, Michael L and Manson, Jamie L and Brechin, Euan K and Cadiou, Cyril and Low, David and McInnes, Eric JL and Winpenny, Richard EP},
  journal={Journal of Physics: Condensed Matter},
  volume={16},
  number={40},
  pages={S4563--S4582},
  year={2004},
  doi={10.1088/0953-8984/16/40/009},
  url={https://iopscience.iop.org/article/10.1088/0953-8984/16/40/009/meta?casa_token=vkuq0heGHysAAAAA:QDIKcjQCT7o75NyXXhyV0_BkeUVg-L128wtyYY7SaVV66eVgSOjkOQcScre9o7SLilFRTNI50XmYzZHTr4FqRoFR_1k}
}

@article{keren2000magnetic,
  title={Magnetic Dilution in the Geometrically Frustrated {SrCr$_{9p}$Ga$_{12-9p}$O$_{19}$} and the Role of Local Dynamics: A Muon Spin Relaxation Study},
  author={Keren, A and Uemura, YJ and Luke, G and Mendels, P and Mekata, M and Asano, T},
  journal={Physical Review Letters},
  volume={84},
  number={15},
  pages={3450},
  year={2000},
  publisher={APS},
  doi={10.1103/PhysRevLett.84.3450},
  url={https://journals.aps.org/prl/abstract/10.1103/PhysRevLett.84.3450}
}

@article{orbach1961spin,
  title={Spin-lattice relaxation in rare-earth salts},
  author={Orbach, R},
  journal={Proceedings of the Royal Society of London. Series A. Mathematical and Physical Sciences},
  volume={264},
  number={1319},
  pages={458--484},
  year={1961},
  publisher={The Royal Society London},
  doi={https://doi.org/10.1098/rspa.1961.02},
  url={https://royalsocietypublishing.org/rspa/article-abstract/264/1319/458/11095/Spin-lattice-relaxation-in-rare-earth-salts?redirectedFrom=fulltext}
}

@article{PhysRevB.47.15342,
  title = {Spin folding in the two-dimensional Heisenberg kagom\'e antiferromagnet},
  author = {Ritchey, I. and Chandra, P. and Coleman, P.},
  journal = {Phys. Rev. B},
  volume = {47},
  issue = {22},
  pages = {15342(R)--15345(R)},
  numpages = {0},
  year = {1993},
  month = {Jun},
  publisher = {American Physical Society},
  doi = {10.1103/PhysRevB.47.15342},
  url = {https://link.aps.org/doi/10.1103/PhysRevB.47.15342}
}

@article{PhysRevX.10.031043,
  title = {Jahn-Teller Effect and Spin-Orbit Coupling: Friends or Foes?},
  author = {Streltsov, Sergey V. and Khomskii, Daniel I.},
  journal = {Phys. Rev. X},
  volume = {10},
  issue = {3},
  pages = {031043},
  numpages = {10},
  year = {2020},
  month = {Aug},
  publisher = {American Physical Society},
  doi = {10.1103/PhysRevX.10.031043},
  url = {https://link.aps.org/doi/10.1103/PhysRevX.10.031043}
}

@article{PhysRevLett.103.077207,
  title = {Phase Diagram and Spin Dynamics in Volborthite with a Distorted Kagome Lattice},
  author = {Yoshida, M. and Takigawa, M. and Yoshida, H. and Okamoto, Y. and Hiroi, Z.},
  journal = {Phys. Rev. Lett.},
  volume = {103},
  issue = {7},
  pages = {077207},
  numpages = {4},
  year = {2009},
  month = {Aug},
  publisher = {American Physical Society},
  doi = {10.1103/PhysRevLett.103.077207},
  url = {https://link.aps.org/doi/10.1103/PhysRevLett.103.077207}
}

@article{boldrin2016orbital,
  title={Orbital frustration in the S= $1/2$ kagome magnet vesignieite, {BaCu$_3$V$_2$O$_8$(OH)$_2$}},
  author={Boldrin, David and Knight, Kevin and Wills, Andrew S},
  journal={Journal of Materials Chemistry C},
  volume={4},
  number={43},
  pages={10315--10322},
  year={2016},
  publisher={The Royal Society of Chemistry},
  doi={https://doi.org/10.1039/c6tc02935c},
  url={https://pubs.rsc.org/tc/article-abstract/4/43/10315/551754/Orbital-frustration-in-the-S-kagome-magnet}
}

@article{PhysRevB.84.224428,
  title = {Heisenberg antiferromagnet on the kagome lattice with arbitrary spin: A higher-order coupled cluster treatment},
  author = {G{\"o}tze, O. and Farnell, D. J. J. and Bishop, R. F. and Li, P. H. Y. and Richter, J.},
  journal = {Phys. Rev. B},
  volume = {84},
  issue = {22},
  pages = {224428},
  numpages = {7},
  year = {2011},
  month = {Dec},
  publisher = {American Physical Society},
  doi = {10.1103/PhysRevB.84.224428},
  url = {https://link.aps.org/doi/10.1103/PhysRevB.84.224428}
}

@article{PhysRevB.87.064416,
  title = {Magnetoelasticity in {ACr$_2$O$_4$} spinel oxides ({$A=$ Mn, Fe, Co, Ni, and Cu})},
  author = {Kocsis, V. and Bord{\'a}cs, S. and Varjas, D. and Penc, K. and Abouelsayed, A. and Kuntscher, C. A. and Ohgushi, K. and Tokura, Y. and K{\'e}zsm{\'a}rki, I.},
  journal = {Phys. Rev. B},
  volume = {87},
  issue = {6},
  pages = {064416},
  numpages = {9},
  year = {2013},
  month = {Feb},
  publisher = {American Physical Society},
  doi = {10.1103/PhysRevB.87.064416},
  url = {https://link.aps.org/doi/10.1103/PhysRevB.87.064416}
}

@article{PhysRevB.83.024405,
  title = {Spin dynamics, short-range order, and spin freezing in {Y$_{0.5}$Ca$_{0.5}$BaCo$_4$O$_7$}},
  author = {Stewart, J. R. and Ehlers, G. and Mutka, H. and Fouquet, P. and Payen, C. and Lortz, R.},
  journal = {Phys. Rev. B},
  volume = {83},
  issue = {2},
  pages = {024405},
  numpages = {12},
  year = {2011},
  month = {Jan},
  publisher = {American Physical Society},
  doi = {10.1103/PhysRevB.83.024405},
  url = {https://link.aps.org/doi/10.1103/PhysRevB.83.024405}
}

@article{jena2027topological,
  title={Topological spin freezing in frustrated quantum materials},
  author={Jena, U and Barman, M and Pradhan, A and Khuntia, P},
  journal={Physics Reports},
  volume={1217},
  pages={1--64},
  year={2027},
  publisher={Elsevier},
  doi={https://doi.org/10.1016/j.physrep.2026.09.009},
  url={https://www.sciencedirect.com/science/article/pii/S0370157326003340?via%3Dihub}
}

@article{PhysRevB.92.180411,
  title = {{Sc$_2$Ga$_2$CuO$_7$}: A possible quantum spin liquid near the percolation threshold},
  author = {Kumar, R. and Khuntia, P. and Sheptyakov, D. and Freeman, P. G. and R{\o{}}nnow, H. M. and Koteswararao, B. and Baenitz, M. and Jeong, M. and Mahajan, A. V.},
  journal = {Phys. Rev. B},
  volume = {92},
  issue = {18},
  pages = {180411(R)},
  numpages = {5},
  year = {2015},
  month = {Nov},
  publisher = {American Physical Society},
  doi = {10.1103/PhysRevB.92.180411},
  url = {https://link.aps.org/doi/10.1103/PhysRevB.92.180411}
}

@article{cho2021studies,
  title={Studies on novel {Yb}-based candidate triangular quantum antiferromagnets: {Ba$_3$YbB$_3$O$_9$} and {Ba$_3$YbB$_9$O$_{18}$}},
  author={Cho, Hwanbeom and Blundell, Stephen J and Shiroka, Toni and MacFarquharson, Kylie and Prabhakaran, Dharmalingam and Coldea, Radu},
  journal={arXiv preprint arXiv:2104.01005},
  year={2021}
}

@article{PhysRevB.43.3284,
  title = {Muon diffusion and spin dynamics in copper},
  author = {Luke, G. M. and Brewer, J. H. and Kreitzman, S. R. and Noakes, D. R. and Celio, M. and Kadono, R. and Ansaldo, E. J.},
  journal = {Phys. Rev. B},
  volume = {43},
  issue = {4},
  pages = {3284--3297},
  numpages = {0},
  year = {1991},
  month = {Feb},
  publisher = {American Physical Society},
  doi = {10.1103/PhysRevB.43.3284},
  url = {https://link.aps.org/doi/10.1103/PhysRevB.43.3284}
}

@article{pratt1997zero,
  title={Zero field $\mu$SR and QLCR in the molecular metal system {(DMe-DCNQI)$_2$Cu}},
  author={Pratt, Francis L and Pattenden, Paul A and Blundell, Stephen J and Jest{\"a}dt, Thomas and Chow, Kim H and Hayes, William and Kato, Reizo and Tamura, Masafumi and Sawa, Hiroshi and Aonuma, Shuji},
  journal={Hyperfine interactions},
  volume={104},
  number={1},
  pages={357--362},
  year={1997},
  publisher={Springer},
  doi={https://doi.org/10.1023/A:1012633422496},
  url={https://link.springer.com/article/10.1023/A:1012633422496}
}

@article{PhysRevLett.56.181,
  title = {Longitudinal-field ${\mathrm{\ensuremath{\mu}}}^{+}$ spin relaxation via quadrupolar level-crossing resonance in {Cu} at 20 K},
  author = {Kreitzman, S. R. and Brewer, J. H. and Harshman, D. R. and Keitel, R. and Williams, D. Ll. and Crowe, K. M. and Ansaldo, E. J.},
  journal = {Phys. Rev. Lett.},
  volume = {56},
  issue = {2},
  pages = {181--184},
  numpages = {0},
  year = {1986},
  month = {Jan},
  publisher = {American Physical Society},
  doi = {10.1103/PhysRevLett.56.181},
  url = {https://link.aps.org/doi/10.1103/PhysRevLett.56.181}
}

@article{yang2024muon,
  title={Muon spin relaxation study of spin dynamics on a Kitaev honeycomb material {H$_3$LiIr$_2$O$_6$}},
  author={Yang, Yan-Xing and Jiang, Cheng-Yu and Huang, Liang-Long and Zhu, Zi-Hao and Chen, Chang-Sheng and Wu, Qiong and Ding, Zhao-Feng and Tan, Cheng and Chen, Kai-Wen and Biswas, Pabi K and others},
  journal={npj Quantum Materials},
  volume={9},
  number={1},
  pages={77},
  year={2024},
  publisher={Nature Publishing Group UK, London},
  doi={https://doi.org/10.1038/s41535-024-00691-x},
  url={https://www.nature.com/articles/s41535-024-00691-x}
}

@article{PhysRevB.100.094418,
  title = {Coexistence of static and dynamic magnetism in the Kitaev spin liquid material {Cu$_2$IrO$_3$}},
  author = {Kenney, Eric M. and Segre, Carlo U. and Lafargue-Dit-Hauret, William and Lebedev, Oleg I. and Abramchuk, Mykola and Berlie, Adam and Cottrell, Stephen P. and Simutis, Gediminas and Bahrami, Faranak and Mordvinova, Natalia E. and Fabbris, Gilberto and McChesney, Jessica. L. and Haskel, Daniel and Rocquefelte, Xavier and Graf, Michael J. and Tafti, Fazel},
  journal = {Phys. Rev. B},
  volume = {100},
  issue = {9},
  pages = {094418},
  numpages = {8},
  year = {2019},
  month = {Sep},
  publisher = {American Physical Society},
  doi = {10.1103/PhysRevB.100.094418},
  url = {https://link.aps.org/doi/10.1103/PhysRevB.100.094418}
}

@article{PhysRevB.107.214404,
  title = {Random singlets in the $s=5/2$ coupled frustrated cubic lattice {Lu$_3$Sb$_3$Mn$_2$O$_{14}$}},
  author = {Lee, Chanhyeon and Lee, Suheon and Kim, Heung-Sik and Kittaka, Shunichiro and Kohama, Yoshimitsu and Sakakibara, Toshiro and Lee, Ki Hoon and van Tol, J. and Gorbunov, Denis I. and Do, Seung-Hwan and Yoon, Sungwon and Berlie, Adam and Choi, Kwang-Yong},
  journal = {Phys. Rev. B},
  volume = {107},
  issue = {21},
  pages = {214404},
  numpages = {8},
  year = {2023},
  month = {Jun},
  publisher = {American Physical Society},
  doi = {10.1103/PhysRevB.107.214404},
  url = {https://link.aps.org/doi/10.1103/PhysRevB.107.214404}
}

@article{PhysRevB.87.184427,
  title = {Muon diffusion and electronic magnetism in {Y$_2$Ti$_2$O$_7$}},
  author = {Rodriguez, J. A. and Yaouanc, A. and Barbara, B. and Pomjakushina, E. and Qu{\'e}merais, P. and Salman, Z.},
  journal = {Phys. Rev. B},
  volume = {87},
  issue = {18},
  pages = {184427},
  numpages = {5},
  year = {2013},
  month = {May},
  publisher = {American Physical Society},
  doi = {10.1103/PhysRevB.87.184427},
  url = {https://link.aps.org/doi/10.1103/PhysRevB.87.184427}
}

\end{document}